\documentclass[11pt]{article}
\pdfoutput=1
\usepackage{graphicx,amssymb,amsfonts,amsmath,amssymb,amscd,amstext, mathrsfs,color}
\makeatletter \@addtoreset{equation}{section} \makeatother

\newcommand{\be}{\begin{eqnarray}}
\newcommand{\ee}{\end{eqnarray}}
\newcommand{\ba}{\begin{array}}
\newcommand{\ea}{\end{array}}
\newcommand{\bal}{\begin{align*}}
\newcommand{\eal}{\end{align*}}

\newcommand{\nn}{\nonumber}

\renewcommand{\(}{\Big(}
\renewcommand{\)}{\Big)}
\renewcommand{\[}{\Big[}
\renewcommand{\]}{\Big]}
\def \<{\langle}
\def \>{\rangle}
\definecolor{ggg}{rgb}{0,.6,0}
\begin{document}
~
\vspace{0.5cm}
\begin{center} {\Large \bf  OTOC of Scalar Field Theory and Superfluid}
\\
                                            
\vspace{1cm}

Wung-Hong Huang*\\
\vspace{0.5cm}
Department of Physics, National Cheng Kung University,\\
No.1, University Road, Tainan 701, Taiwan\\
                      
\end{center}
\vspace{1cm}
\begin{center} {\large \bf  Abstract} \end{center}
The discretization of the massive scalar field theory with both $  \phi^3$  and $  \phi^4$ potentials on a lattice yields a system of coupled anharmonic oscillators with quadratic, cubic, and quartic interaction potentials.  We show that it also describes helium atoms linked by van der Waals forces, which  vibrate about the stationary point  with different potential coefficients. The out-of-time-order correlator (OTOC) therein are studied by  Hashimoto’s  quantum mechanics approach in the second quantization method.  We derive several  analytic relations up to the second-order perturbation and  employ the results to numerically evaluate  the  thermal OTOC of three-helium-atom system. The dominance of the quartic interaction, shown from the analytic relations,  is consistent with the Lyapunov exponent $\lambda_L\sim T^{1/4}$ which diagnoses quantum chaos.  We also investigate the system of N helium atoms and its relation to lattice scalar field theory on 
N sites. We establish a duality between them and discuss its properties.
\\
\\
\\
\\
\\
\begin{flushleft}
* Retired Professor of NCKU, Taiwan. \\
* E-mail: whhwung@mail.ncku.edu.tw
\end{flushleft}
\newpage
\tableofcontents
 

\section{Introduction}
The out-of-time-ordered correlator (OTOC), $C_T(t)$, of two  Heisenberg-picture operators, $W(t)$ and $V(0)$,  defined by 
\be
 C_T(t)=-\<[W(t),V(0)]^2\>_T
\ee
 was introduced many years ago by Larkin and Ovchinnikov for calculating superconducting current vertex correction \cite{Larkin}. Recently, Kitaev \cite{Kitaev15} revived interest in this quantity and found that the OTOC of Sachdev–Ye–Kitaev (SYK) model \cite{Kitaev15,Sachdev} exhibits exponential growth   \cite{Maldacena15,Maldacena16,Kitaev15c}. After Maldacena, Shenker, and Stanford found that the Lyapunov exponent associated with quantum  chaos   saturate the bound, MSS bound \cite{Maldacena15}, the properties of OTOC  attracted widespread attention across various fields of physics, including conformal field theory and AdS/CFT duality \cite{Shenker13a, Shenker14, Roberts14, Shenker13b, Susskind, Verlinde}.

In the semiclassical limit, by letting W(t) = x(t) and V = p, the relationship between OTOC and chaos can be easily seen : By the classical–quantum correspondence, the commutation relation is replaced by the Poisson bracket, $[A, B]/i\hbar\to \{A,B\}$   and 
\be
-{1\over\hbar^2}\<[x(t),p(0)]^2\to \{x(t),p(0)\}^2=\({\partial x(t)\over \partial x(0) }{\partial p\over\partial p }-{\partial x(t)\over\partial p  }{\partial p\over \partial x(0)}\)^2= \({\partial x(t)\over \partial x(0)}\)^2 
\ee
thus we find that OTOC,  $C_T(t)  =\hbar^2({\partial x(t)\over \partial x(0)})^2 $.  It is well known that classically chaotic systems have Lyapunov exponent $\lambda_L$ with ${\partial x(t)\over \partial x(0)}\sim  e^{\lambda_L t}$ which measures the sensitivity of the final position to the initial position, and thus the 
the classical diagnostic of the butterfly effect and chaos.  It seems natural to promote the squared commutator to be a diagnosis of quantum chaos.  Then, the quantum OTOC is expected to grow as $\sim  e^{2\lambda_L t}$ in which $\{x(t),p(0)\}$  are replaced by  a pair of local operators $\{W(t,x),V(0 )\}$ as studied in  \cite{Maldacena16, Roberts14}\footnote{Note that not all quantum many-body systems have a semiclassical limit and  some integrable systems could exhibit early-time exponential growth due to unstable dynamics.}.

On the gravity side, one can compute the Lyapunov exponent  $\lambda_L$ which characterizes the growth rate of chaos. It obeys an intriguing universal bound in terms of the temperature, the MSS bound:
\be
\lambda_L \le  {2\pi  T}
\ee
which was found in \cite{Maldacena16} along these lines.  Since then, many studies have investigated this problem in external fields and in higher-gravity theories; see, e.g., \cite{Andrade,Ross,Huang16,Huang17,Huang18}.

The quantum-mechanical framework for calculating out-of-time-order correlators (OTOCs) was developed by Hashimoto and collaborators in \cite{Hashimoto17,Hashimoto20a,Hashimoto20b}.   For a simple harmonic oscillator (SHO), the OTOC can be obtained exactly and exhibits purely oscillatory behavior. In an interesting study, \cite{Hashimoto20a}, an early-time exponential growth of the OTOC was identified in a system of nonlinearly coupled oscillators—a feature reminiscent of gauge theories \cite{Savvidy}. This framework has since been applied to a variety of systems, including many-body physics, as illustrated, for example, in \cite{Swingle-a}.

The properties of  OTOC  are mostly found by first quantization method where the initial step involves numerically solving the Schrödinger equation to obtain the wavefunction \cite{ Hashimoto17, Hashimoto20a, Hashimoto20b, Romatschke}. In a series of paper  \cite{Huang2013,Huang2311,Huang2407} and \cite{Huang25} we begin to study OTOC by analytic method under perturbation in second  quantization method.  The quantization method has the advantage that the properties of any quantum level "n"  can be determined analytically, whereas the wavefunction approach can determine the properties of a quantum level "n"  only after carrying out numerical evaluations step by step.

However, the second  quantization method, which need not to  numerically solve the Schrödinger equation,  does not find the exponential growth in the initial studies.  This is because the perturbation order considered in \cite{Huang2013} is too small, whereas the systems studied in \cite{Huang2311,Huang2407} are not coupled oscillators.

 In the previous paper \cite{Huang25}, we investigated the OTOC of interacting  $\phi^4$ scalar field theory by placing it on a square lattice.  The theory becomes a quantum mechanical system of coupled anharmonic oscillators which describes a simple harmonic oscillator with extra quartic potential.  At second order in perturbation theory, the quantity exhibits exponential growth over an extended early-time window, with a Lyapunov exponent $\lambda_L\sim T^{1/4}$,  signaling quantum chaos. 

 In this paper  we   extend  the model to  lattice scalar field theory with both $\phi^3$ and $\phi^4$ potential and show that it describes the helium-atom system while with different potential coefficients.  Then, we investigate the OTOC therein  and show that the its Lyapunov exponent $\lambda_L\sim T^{1/4}$. In particular, we establish the duality between the scalar field theory and the superfluid.

This paper is organized as follows.

In Section 2, we quickly review  Hashimoto's method  of  calculating quantum mechanic  OTOC  in SHO and then, use the second quantization method to obtain the same result. 

In Section 3,   we  extend   previous model to $\phi^3+\phi^4$ scalar field theory by placing it on a square lattice and see that the discretization of the  theory  on a lattice yields  a system of coupled  anharmonic oscillators  with quadratic, cubic and quartic interaction potentials. 

In Section 4,   we consider  helium atoms linked by van der Waals forces, which  vibrate about the stationary point and see that the lattice version of scalar theory can describe it while  with different potential coefficients.

In Section 5,  we use the Hamiltonian to investigate the OTOC therein  by  Hashimoto’s  quantum mechanics approach in the second quantization method.  We derive several  analytic relations up to the second-order perturbation. The dominance of the quartic interaction, as shown by the analytic relations,  is consistent with the  temperature dependence of the Lyapunov exponent discussed in the next Section.

In Section 6, we  employ the analytic relations to numerically evaluate  the  thermal OTOC of three-helium-atom system.  We see that it exhibits   exponential growth over a long time window  in the early stages, with Lyapunov exponent $\lambda_L\sim T^{1/4}$,  which diagnoses quantum chaos. 

In Section 7, we extend the investigation to the 4-helium-atom system and study its relation to lattice scalar field theory.

In Section 8,  We extend the investigations to N-site systems.  An interesting duality between lattice scalar field theory and  helium-atom system  is derived. The last section gives a brief summary.

\section{OTOC in Quantum Theory }
\subsection{Hashimoto's approach to OTOC}
We first review the  Hashimoto's method of calculating  OTOC in quantum mechanic  model \cite{
 Hashimoto17}.     For a general time-independent Hamiltonian: $H = H(x_1,....x_n,p_1,....p_n)$ the function of  OTOC is defined by
\begin{align}
 C_T(t)&\boxed{\equiv -\<[x(t),p(0)]^2 \>_T }  \\
&= {1\over Z}\sum_ne^{-\beta E_n}\,c_n(t), ~~~  c_n(t)\equiv -\<n|  [x(t),p(0)]^2         |n\>   \label{TC}
\end{align}
where $|n\>$ are the basis of the Hilbert space. 
Inserting  the  complete set $\sum_m|m\>\<m|=1$ then
\begin{align}
  c_n(t)    =& -\sum_m\<n|  [x(t),p(0)]|m\>\<m|  [x(t),p(0)] |n\>\  \boxed{ =   \sum_m(ib_{nm})(ib_{nm})^*} ~\label{cn}\\
b_{nm}\equiv& -i\<n|  [x(t),p(0)]|m\>,~~b_{nm}^*=b_{mn} 
\end{align}
To proceed, we substituting a relation $ x(t) = e^{ iHt/\hbar  }\,x\,e^{- i  Ht/\hbar} $ and inserting the completeness relation again, then we have the final relation
\begin{align}
 b_{nm} \equiv& -i\<n|  x(t) p(0)|m\> +i\<n| p(0) x(t)|m\>\nn\\
 =&-i\sum_k\<n|  e^{ i\  Ht /\hbar}\,x\,e^{- i Ht/\hbar}|k\>\<k| p(0)|m\>+i\sum_k<n| p(0) |k\>\<k|e^{ i  Ht /\hbar}\,x\,e^{- i  Ht/\hbar}|m\>  \nn\\
 =& -i\sum_k\(e^{i  E_{nk}t/\hbar}x_{nk}p_{km}-e^{i E_{km}t/\hbar}p_{nk}x_{km}\)
\end{align}
where
\begin{align}
 E_{nm}= E_n-E_m,~~ x_{nm}=\<n| x|m\> ,~~p_{nm}=\<n|p |m\>~~~~\label{Enm}.
\end{align}
We will consider the system with   Hamiltonian
\begin{align}
H=\sum_i{p_i^2\over 2M}+U(x_1,....x_N)~~\to~~[H,x_i] = - i\hbar { p_i\over M} 
\end{align}
where  $M$ is the particle mass. Using the relations
\begin{align}
p_{km}=&\<k|p |m\>={iM\over \hbar }\<k|[H,x] |m\>={iM\over \hbar }\<k|(E_k\,x)-(x\,E_m) |m\>={iM\over \hbar }(E_{km})x_{km} 
\end{align}
then we have a simple formula
\be
\boxed{ b_{nm} = { M\over \hbar }\sum_k\,x_{nk}x_{km}\(e^{i  E_{nk}t/\hbar} E_{km} -e^{i  E_{km}t/\hbar}E_{nk}\)} ~~~~~~~\label{bnm}
\ee
We can compute the OTOC using eq.(\ref{bnm}) once the values of  $x_{nm}$ and $E_{nm}$  in eq.(\ref{Enm})  are known.
\\

In the following, we first summarize Hashimoto’s wavefunction method for calculating the OTOC of a simple harmonic oscillator (SHO), and then present our second-quantization approach, which yields the same result.
\subsection{Simple harmonic oscillator :   wavefunction method}
The SHO is an integrable, non-chaotic system whose Hamiltonian $H$, energy spectrum $E_n$, and eigenfunctions $\Psi_n(x)$ are standard results in quantum mechanics textbooks. 
\begin{align}
 &H={p^2\over 2M}+{M \omega^2\over2}x^2,~~~E_n=\hbar\omega\left(n+\frac{1}{2}\right),  \\
&\Psi_n(x) = {1\over \sqrt{2^n\,n!}}\({M\omega\over \pi\hbar}   \)^{1/4}\,e^{-{M\omega x^2\over 2\hbar}}\,H_n\(\sqrt{M\omega\over \hbar}\,x\)~~~n =0,1,2,\cdots   
\end{align}
The functions $H_n(n)$ are the  Hermite polynomials.  Using the orthogonal and  recurrence relations of Hermite polynomials 
\begin{align}
\int dx H_m(x)H_n(x)e^{-x^2}=\sqrt \pi \ 2^n\ n! \ \delta_{nm},~~x H_{n}(x)(x) ={1\over2}H_{n+1}(x)+nH_{n-1}
\end{align}
the function $x_{nm}$ in eq.(\ref{Enm}) has a simple form 
\begin{align}
  x_{nm}=&\int_{-\infty}^{\infty} dx \,\Psi^*_n(x)\,x\,\Psi_m(x)\\
=& {1\over \sqrt{2^n\,n!}}{1\over \sqrt{2^m\,m!}}\({1\over \pi}   \)^{1/2}\,\int_{-\infty}^{\infty} dx e^{-{M\omega x^2\over  \hbar}}  H_n\(\sqrt{M\omega\over \hbar}\,x\)\ \sqrt{M\omega\over \hbar}\,x \     H_m\(\sqrt{M\omega\over \hbar}\,x\) \nn \\
=&{1\over \sqrt{2^n\,n!}}{1\over \sqrt{2^m\,m!}}\({1\over \pi}   \)^{1/2}\,\sqrt{\hbar\over M\omega}\, \int_{-\infty}^{\infty} dy e^{-y^2 }  H_n(y) \[ {1\over2} H_{m+1}(y)+mH_{m-1}(y)\]  \nn  \\     
=& \sqrt{\hbar\over  2M\omega}\, \(\sqrt{n }  \ \delta_{n,m+1}+\sqrt{n+1 }  \ \delta_{n,m-1}\), ~~~~~~n,m=0,1,2,\cdots~~~~~~\label{xnm}
\end{align}
Substituting above expressions into  (\ref{Enm}) and  (\ref{bnm}) we obtain 
\begin{align}
 b_{nm}(t) =&{ M\over \hbar }\sum_k\,x_{nk}x_{km}\(e^{i  E_{nk}t/\hbar} E_{km} -e^{i E_{km}t/\hbar}E_{nk}\) \nn \\
=& \hbar \ (-{n \cos (  \omega t)} +  {  (n+1) \cos (  \omega t )})\ \delta_{m,n} =\hbar \cos (\omega t)\ \delta_{nm}        \label{first}    
\end{align}
The first term in (\ref{first}) arises from  k=n-1, while the second term arises from  k=n+1. Then
\begin{align}
c_n(t)=&   \hbar^2  \cos^2 (  \omega t),~~~C_T(t)=  \hbar^2 \cos^2(  \omega t) ~~~~~~~~~~~\label{HR}
\end{align}
It can be seen that both  $c_T(t)$ and $C_T(t)$  are periodic functions and depend on neither the energy level 
$n$   nor the temperature $T$. This is a special property of the harmonic oscillator among the examples considered.
\subsection{Simple harmonic oscillator :  second quantization method}
In second quantization, the states $|n\>$ are created and annihilated by the operators $a^\dag$ and $a$ respectively. There are following basic properties
\begin{align}
& [a,a^\dag]=1,~~~[a,a]= [a^\dag,a^\dag]=0,~~~~\<n|m\>=\delta_{m,n}\\
& a^\dag|n\>= \sqrt{n+1} |n+1\>,~~~  a|n\>= \sqrt{n} |n-1\>,~~~a^\dag a |n\>=n |n \>
\end{align}
Applying above  relations and following definitions
\begin{align}
&x=\sqrt{\hbar\over2M\omega}(a^\dag+a ),~~~p= i\sqrt{M\omega\hbar\over2}(a^\dag-a) 
\end{align}
to SHO,  the Hamiltonian $H$, spectrum $E_n$ and $E_{nm}$ become 
\begin{align}
  H=&{p^2\over 2M}+{M\omega^2\over2}x^2=-{\omega\hbar\over4 }(a- a^\dag)^2+{\omega\hbar\over4 }(a+ a^\dag)^2   = \hbar\omega \( a^\dag a+ \frac{1}{2}\) \\
H|n\>=&E_n|n\>,~~E_n=\hbar\omega\left(n+\frac{1}{2}\right), ~~~E_{nm}=\hbar\omega(n-m) \label{EH}
\end{align}
The basic  relations
\begin{align}
x|n\>=\sqrt{\hbar\over2M\omega}(a^\dag+a ) |n\>=\sqrt{\hbar\over2M\omega}\ \sqrt{n}|n-1\>+  \sqrt{\hbar\over2M\omega}\ \sqrt{n+1} |n+1\>
\end{align}
quickly leads to
\begin{align}
x_{nm} \equiv&\<n|x|m\>=\sqrt{\hbar\over2M\omega}\( \sqrt{m}\ \delta_{n,m-1}+   \sqrt{m+1}\ \delta_{n, m+1}\)   \label{SQxnm}
\end{align}
which exactly reproduces (\ref {xnm}) and, therefore the values of  $b_{nm}$, $c_n(t)$ and $C_T(t)$ in (\ref{HR}).  
%
\section{Scalar Field Theory and Coupled Anharmonic Oscillator} \label{Scalar}
\subsection{Lattice scalar field theory with both $\phi^3$ and $\phi^4$ potentials}
The Hamiltonian for a d-dimensional massive scalar field with both $\phi^4$ and $\phi^3$ potentials is
\be
{\cal H}=\frac{1}{2}\int d^{d-1}x\left[\pi(x)^2+\vec\nabla\phi(x)^2+m^2\phi(x)^2+{\hat\lambda_3\over 12}\phi(x)^3+{\hat\lambda_4\over 12}\phi(x)^4 \right] \ .
\ee
To evaluate the OTOC of the scalar field theory considered above, we place it on a square lattice with lattice spacing  $\delta$, so that $ {\cal H}= \delta^{d-1}\cdot{ H}$
\be
H=  \sum_{\vec n}\left\{{1\over2}  {p(\vec n)^2 }+\sum_i{1\over 2 \delta^2} \(\phi(\vec n)-\phi(\vec n-\hat{a}_i)\)^2+{1\over2}m^2\phi(\vec n)^2+{\hat\lambda_3\over 24}\phi(\vec n)^3+{\hat\lambda_4\over 24}\phi(\vec n)^4 \right\} \ ,
\ee
where $\hat{a}_i$ are d-dimensional unit vectors along the spatial directions of the lattice and $\vec n$ denotes the position of  a lattice site.  We can  then define 
\be
&& X(\vec n)={\phi(\vec n)\over \delta^{d/2}}, ~~~ P(\vec n)={p(\vec n) \over \delta^{d/2}}, ~~ M={1\over \delta}, ~~\tilde \omega=  m\ \delta^{ 2}, ~~~ \Omega={ \delta^2}, ~~~ \lambda_k={\hat \lambda_k \over 24}\ \delta^{3d-2} 
\ee 
to obtain the lattice Hamiltonian  $H= \sum_{\vec n}\ H_{\vec n}$ with
\be
 H_{\vec n}= \frac{P(\vec n)^2}{2M}+\frac12 M \[\tilde\omega^2 X(\vec n)^2+\Omega^2\sum_i\Big( X(\vec n)-X(\vec n-\hat{a}_i)\Big)^2+2\lambda_3\,X(\vec n)^3+2\lambda_4\,X(\vec n)^4\]  \label{HH}
\ee 
where $\vec n$ is an unit vector.  We see that the Hamiltonian describes an infinite family of coupled d-1 dimensional oscillators.
\subsection{Lattice scalar field theory and coupled anharmonic oscillators}
We begin with the simplest non-trivial case, three coupled oscillators, and define new coordinates\footnote{This is one of the possible coordinate transformations that yields a simple functional form of the Hamiltonian. In short, the quadratic term in the Hamiltonian should be $x_i^2$ not $x_ix_j$.  The quartic term should take only the forms $x_i^4,x_ix_j^3$,  or $x_i^2x_j^2$; it should not include terms such as $x_ix_jx_kx_\ell$ or  $x_ix_jx_k^2$, where all indices are different.}
\be
X_1\to x_1+\sqrt{3\over 2}x_2,~X_2\to -x_1,~X_3\to   x_1-\sqrt{3\over 2}x_2            \label{x3}
\ee
The  Hamiltonian becomes
\begin{align}
{\color{blue}  H= {1\over 2}\( p_1^2+ \tilde\omega_1 ^2 x_1^2+ p_2^2+\tilde\omega_2 ^2 x_2^2+p_3^2\)+{\tilde\lambda_3 }\,\(x_1^3+9x_1  x_2^2\) +{\tilde\lambda_4 }\,\(  x_1^4+6 x_1^2 x_2^2+{3\over2} x_2^4\) }  \label{V1}
\end{align}
where we set M=1 and define the new parameters properly\footnote{The detailed calculation is shown in Sec.~\ref{An}.}. The coordinate $x_3$ does not appear  in eq.(\ref{x3}) and corresponds to the free   mode, with momentum $p_3^2$ in the above Hamiltonian.

The interaction form in Eq. \eqref{V1} shows that  the Hamiltonian, besides the free mode,  describes two coupled anharmonic oscillators, each consisting of a harmonic oscillator with cubic self-interaction, $ \tilde\lambda_3 x_1^3 $,  quartic self-interactions, ${\tilde\lambda_4 }\, (x_1^4+{3\over2} x_2^4)$,                                 together with the coupling term  $9\tilde\lambda_3 \ x_1  x_2^2+6{\tilde\lambda_4 }\,  x_1^2 x_2^2  $.  See the figure 1.

\scalebox{0.35}{\hspace{10cm}\includegraphics{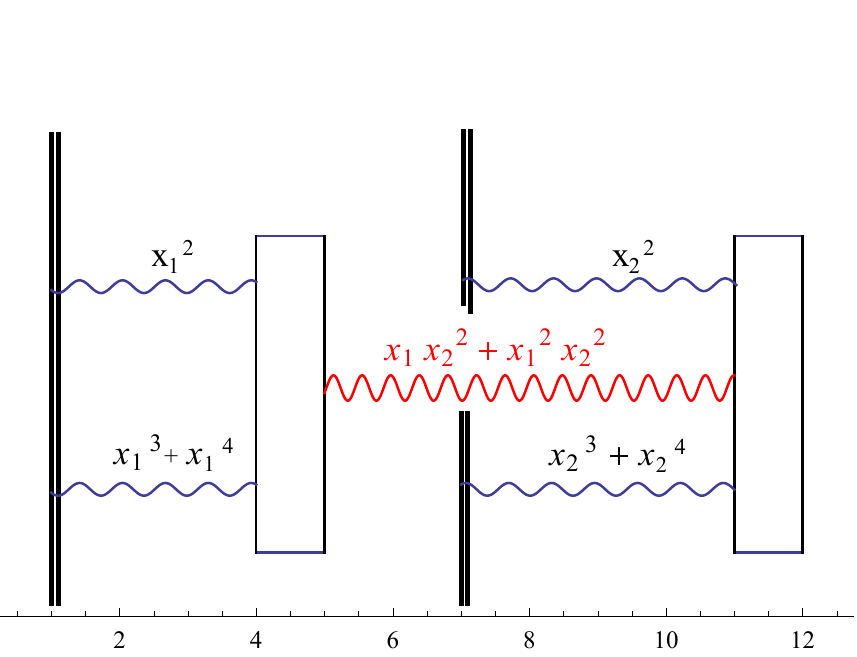}}
\\
{Figure 1:    Two coupled anharmonic oscillators with quadratic potential $3 \left(x_1^2+x_2^2\right) \omega ^2+3 x_2^2 \Omega ^2$, cubic potential $\tilde\lambda_3 x_1^3$, quadratic potential ${\tilde\lambda_4 }\, (x_1^4+{3\over2} x_2^4)$ and {\color{red}coupling interaction $ 9\tilde\lambda_3 x_1  x_2^2+6{\tilde\lambda_4 }\,  x_1^2 x_2^2$}. }
\\

Let us discuss about the properties of lattice Hamiltonian  eq.(\ref{V1}) :

1. Since the lattice scalar field theory reduces to a quantum-mechanical system, we will employ Hashimoto’s approach to study its OTOC in the following sections.

2. We have studied the case without the $\lambda_3\phi^3$ potential in  \cite{Huang25} and found that the system exhibits quantum chaos, with a Lyapunov exponent whose temperature dependence is $\lambda_L\sim T^{1\over4}$. The analysis presented in this paper will show that the Lyapunov exponent of the system with both the   $\lambda_3\phi^3$ and $\lambda_4\phi^4$ potentials is identical to that of the system with only the $\lambda_4\phi^4$ potential.

3. We will show in next section that the lattice scalar field system with the $\lambda_3\phi^3$ and $\lambda_4\phi^4$ potentials  also describes helium atoms linked by van der Waals forces, which  vibrate about the stationary point  {\it while with different potential coefficients}. Thus, the Lyapunov exponent of the helium atom exhibits the same behavior as a system with only the potential $\lambda_4\phi^4$ in  \cite{Huang25}.
\section{Helium Atom System and  Superfluid} \label{Helium}
\subsection{Hamiltonian of superfluid and  Lennard-Jones  potential}
 Superfluid is a weakly bound quantum molecule made of  helium atoms linked by van der Waals forces. To describe the quantum superfluid we begin with  the Hamiltonian of N-body system
\be
&&H_{QM}=\sum_i^N{-\nabla_{X_i}^2\over 2m}+{1\over2} \sum_{i,j}{  V}(X_i-X_j)
\ee
The interatomi potential $ V(X_i-X_j)$ is described by standary Lennard-Jones  Potential : 
\be
V(r)=K \left(\frac{r_s^{12}}{r^{12}}-2\frac{ r_s^6}{r^6}\right)
\ee
where $K>0$ and $ r_s$ is the  distance at which the potential reaches its minimum (equilibrium separation) as shown in figure 2. 
\\

\scalebox{0.45}{\hspace{8cm}\includegraphics{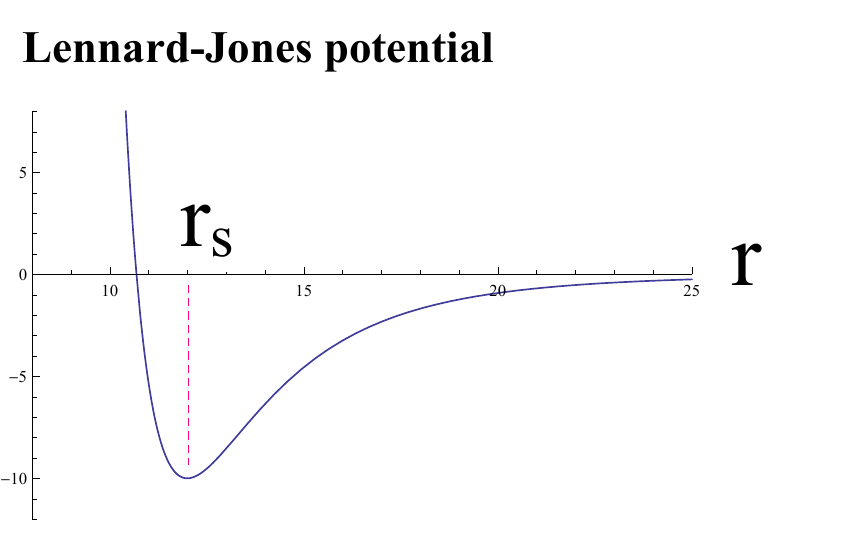}}

~~~~~~~~~~~~~~Figure 2. Lennard-Jones  Potential with minimum at $ r=r_s$. 
\\

 Key features of the  potential are : \\
$\bullet$  Short-range repulsion ($r>r_s$): Overlapping electron clouds and Pauli exclusion cause a steep rise in potential energy (V(r)) as atoms get closer.
\\
$\bullet$ Attractive well ($r\approx r_s$): Instantaneous fluctuations in helium's tight electron cloud induce temporary dipoles - London dispersion forces - creating a shallow potential minimum scaling asymptotically as ($-r_s^6/r^6$) at very large distances due to retardation.
\\

To study the  the low energy property we expand the potential about the stationary point $r=r_s$ to forth order
\begin{align}
V(r)=&-K+\frac{36 K (r-r_s)^2}{r_s^2} -\frac{252 K (r-r_s)^3}{r_s^3}+ \frac{1113 K (r-r_s)^4}{r_s^4}+...\\
\equiv&\boxed{ \bar V_0+\bar V_2\cdot \bar r^2+\bar V_3\cdot \bar r^3+\bar V_4\cdot \bar r^4+... } \label{V}
\end{align}
where we define $\bar r\equiv r-r_s$ and four constants $\bar V_i$.    Notice that $\bar V_2,\ \bar V_4 >0$, whereas $\bar V_3<0$.\\

The atom's equilibrium position is at $\bar r=0$, while the displacement $\bar r $ characterizes the quantum fluctuation about this equilibrium. In the following sections, we use this potential to quantize the coordinate $\bar r$  and its conjugate momentum in order to investigate the out-of-time-order correlator (OTOC) of helium atoms.
\subsection{Two-helium-atom system: a simple anharmonic oscillator}
Let us begin with the simplest case : two helium atoms on a one-dimensional line. The Hamiltonian is 
\begin{align}
H  =&   {1\over 2m }(P^2_{X_1}+P^2_{X_2})+   V(X_1-X_2) = - {1\over 2m }(P^2_{R}+P^2_{x})+   V(x)    \label{H3},
\end{align}
where  $R\equiv {1\over \sqrt{2}}(X_1+X_2),~x\equiv {1\over \sqrt{2}}(X_1-X_2) $. 

To proceed we  expand the potential about the stationary point $x=x_s$ to forth order  and 
define $\bar x\equiv x-x_s$, i.e. eq.(\ref{V}), the  Hamiltonian to be considered has a simple form
\begin{align}
H  =&\(- {P^2_{R} \over 2m}+   \bar V_0 \)+ \left(\(-{P^2_{\bar x}\over 2m}+ {\bar V_2}  \bar x ^2\)+\bar V_3\cdot   \bar x ^3+\bar V_4 \cdot   \bar x ^4+...   \right),~~~\omega=\sqrt{2\bar V_2\over m}   \label{H2}
\end{align}
The first part describes a free particle, which is trivial, while the second part describes a harmonic oscillator with frequency
\be
\omega=\sqrt{2\bar V_2\over m}
\ee
with additional cubic and quartic interactions. 

The OTOC of a  harmonic oscillator with additional cubic and quartic interactions have been studied before in  \cite{Hashimoto20a,Romatschke,Huang2311,Huang2407}. None of these systems displays exponential growth.
\subsection{Three-helium-atom system :  coupled anharmonic oscillators} \label{Three-helium}
The Hamiltonian of three helium atoms on a one-dimensional line is
\begin{align}
H =& {1\over 2m }(P^2_{X_1}+P^2_{X_2}+P^2_{X_3})+   V(X_{12})+V(X_{23}),~~~X_{ij}= X_i-X_j   
\end{align}
where the  potential $V$  is used to model a linear-chain system. We use  a   new normal coordinates ($x_1,x_2,x_3$)\footnote{This is one of the orthogonal transformation of coordinates}
\begin{align}  
&X_1=\frac{x_1}{\sqrt{2}}+\frac{x_2}{\sqrt{6}}+\frac{x_3}{\sqrt{3}} ,X_2=-\frac{2 x_2}{\sqrt{6}}+\frac{x_3}{\sqrt{3}} ,X_3=-\frac{x_1}{\sqrt{2}}+\frac{x_2}{\sqrt{6}}+\frac{x_3}{\sqrt{3}}   \label{x33}
\end{align}
which leads to  the simple relations 
\begin{align} 
&   X_1^2+X_2^2+X_3^2   =x_1^2+x_2^2+x_3^2  \\
&{1\over 2m }(P^2_{X_1}+P^2_{X_2}+P^2_{X_3})={1\over 2m }(P^2_{x_1}+P^2_{x_2}+P^2_{x_3})           
\end{align}
and
\begin{align}
   & X_{12}^2+X_{23}^2 =x_1^2+3 x_2^2            \\
 & X_{12}^3+X_{23}^3 = \frac{x_1 \left(x_1^2+9 x_2^2\right)}{\sqrt{2}}         \\
  &X_{12}^4+X_{23}^4 =\frac{1}{2} \left(x_1^4+18 x_2^2 x_1^2+9 x_2^4\right)
\end{align} 
To proceed, we expand  the potentials $V(X_{12}),V(X_{23}) $ about the stationary point $X_{s}$,  to fourth order,  as in eq.(\ref{V}),   and  define $\bar x\equiv x-x_s$. This yields a simple Hamiltonian for studying the OTOC of the three helium atoms
 {\color{blue} 
\begin{align} 
H=& \({P^2_{\bar x_3} \over 2m }+\bar V_0\)+\nn\\
& { P^2_{\bar x_1}+P^2_{\bar x_2}\over 2m }  +{1\over2}\bar V_2\cdot (\bar x_1^2+3\ \bar x_2^2)+\bar V_3\cdot \left( \bar x_1^3+9\bar x_1 \bar x_2^2\right)+\bar V_4\cdot\left(\bar x_1^4+18 \bar x_1^2\bar x_2^2+9 \bar x_2^4 \right)+...
  \label{VH3}
\end{align}}
where we  redefine the constant parameters $\bar V_i$. The first part describes  a free   particle, which is trivial,  while the second part describes two  harmonic    oscillators   of frequency 
\be  
\omega_1=\sqrt{\bar V_2\over m},~~\omega_2=\sqrt{3\bar V_2\over m}  \label{omega}
\ee 
respectively and are coupled to each other with cubic and  quartic  interactions. 

Note that Eq. (\ref{VH3}) describes three helium atoms coupled in a linear open chain, where the first atom couples to the second and the second to the third. We can also consider a cyclic configuration, namely a closed chain, with an additional coupling between the first and third atoms. The Hamiltonian of closed chain is
{\color{blue} 
\begin{align}
H_c=& \({P^2_{\bar x_3} \over 2m }+\bar V_0\)+\nn\\
& { P^2_{\bar x_1}+P^2_{\bar x_2}\over 2m }  +{1\over2}\bar V_2\cdot (\bar x_1^2+\ \bar x_2^2)+\bar V_3\cdot \left( \bar x_1^3-3\bar x_1 \bar x_2^2\right)+\bar V_4\cdot\left(\bar x_1^4+2 \bar x_1^2\bar x_2^2+  \bar x_2^4 \right)+...
  \label{VH3c}
\end{align}}
As in the linear open-chain system, the first part describes a free particle with coordinate $\bar x_3$, which is trivial. The second part describes two harmonic oscillators with coordinates $\bar x_1$,$\bar x_1$, and  frequencies
\be  
\omega_1=\omega_2=\sqrt{ \bar V_2\over m}  
\ee respectively, which are coupled to each other with cubic and  quartic  interactions. 

We will calculate the OTOC of the three helium atoms to second order of the interactions in Sec.\ref{Three} and Sec.\ref{OTOC}, using the perturbation formulas presented in Section \ref{Perturbation}. The result demonstrates that quartic interactions between two coupled oscillators are essential for the emergence of the $T^{1/4}$  scaling in the Lyapunov exponent of the OTOC. 
\subsection{Perturbation  formulas}  \label{Perturbation}
The ground state of a simple harmonic oscillator has the well-known zero-point energy given in Eq. (\ref{EH}).
\begin{align}
&H^{(0)}|n ^{(0)}\>)=E^{(0)}(n ^{(0)}) =    \hbar \omega       (n ^{(0)}+{1\over2})
\end{align}
To study the higher-order property, we need the second-order perturbation formulas from a quantum mechanics textbook :
\begin{align}
{E_n}&= E^{(0)}_n +  \ \<n^{(0)} | V   |n^{(0)}  \> +   \sum_{k\ne m}{| \<k^{(0)} |V|n^{(0)} \> |^2   \over E^{(0)}_n -E^{(0)}_k}+ {\cal O}(g^3)\\
  {|n\>}&= |n^{(0)} \>+  \sum_{k\ne n}|k^{(0)} \>{\<k^{(0)} |  V    |n^{(0)} \> \over E^{(0)}_n -E^{(0)}_k }  -{1\over2} \  |n^{(0)}  \>\sum_{k\ne n}{| \<k^{(0)} |V|n^{(0)} \> |^2   \over (E^{(0)}_n -E^{(0)}_k)^2}     \nn   \\
&~~~ -  \sum_{k\ne n}|k^{(0)} \>{\<k^{(0)} |  V    |n^{(0)} \>  \<n^{(0)} |  V    |n^{(0)} \> \over (E^{(0)}_n -E^{(0)}_k )^2}+    \sum_{k\ne n}\sum_{\ell\ne n}|k^{(0)} \>{\<k^{(0)} |  V    |\ell^{(0)} \> \over E^{(0)}_n -E^{(0)}_k }{\<\ell^{(0)} |  V    |n^{(0)} \> \over E^{(0)}_n -E^{(0)}_\ell }
\end{align}
where the potential V can be read from eq.(\ref{H2}) for 2 helium system  and eq.(\ref{VH3}) for 3 helium system. 

In the following section, we will use the formulas above to calculate :

1.  Perturbative Energy   $\widetilde E$. 

2. Perturbative state $\widetilde{|n\>}$. 

3. Perturbative matrix elements $\widetilde{x_{mn}}$. 
\\
Using these analytical results, we perform numerical summation to calculate  thermal OTOC and study its properties. 
\section{Three  Helium Atoms  : Analytic Relation    of $c_n(t)$}  \label{Three}
We now follow the scheme used for the two-helium-atom system to find analytic expressions for  $c_T(t)$ in the three-helium-atom system. Note that the states of the two- and three-helium-atom systems are $|n\>$ and $|n_1, n_2\>$ respectively, since the number of degrees of freedom, excluding the trivial free-particle motion, is one and two, respectively.
\subsection{Perturbative energy $\widetilde{E}$ and the dominance of quartic interaction}
\subsubsection{Perturbative energy $\widetilde{E}$}
We begin by calculating the corrections to the energy and state arising from the extra potential.
$V$ in eq.(\ref{VH3}).  The crucial quantity $\<k_1,k_2|V|n_1, n_2\>$, after calculation\footnote{We study the open-chain case. The closed-chain case is expected to exhibit the same quantum-chaos properties.}, is
 \begin{align}
\<k_1,k_2|V|n_1, n_2\> \equiv&\<k_1,k_2| \bar V_3\cdot \left( \bar x_1^3+9\bar x_1 \bar x_2^2\right)+\bar V_4\cdot\left(\bar x_1^4+18 \bar x_1^2\bar x_2^2+9 \bar x_2^4 \right) |n_1, n_2\>   \nn 
\\
=& \frac{1}{4} \left(9 \sqrt{n_2+1} \sqrt{n_2+2} \sqrt{n_2+3} \sqrt{n_2+4}\cdot  \bar V_4 \cdot\delta_{k_1,n_1} \delta_{k_2,n_2-4}+...\right. \nn \\
&+ \sqrt{2} \sqrt{n_1+1} \sqrt{n_1+2} \sqrt{n_1+3} \cdot  \bar V_3 \cdot \delta_ {k_1,n_1+3} \delta _{k_2,n_2})+  ....\nn         \\
 &+\left.9 \sqrt{n_2-3} \sqrt{n_2-2} \sqrt{n_2-1} \sqrt{n_2}\cdot  \bar V_4 \cdot \delta_{k_1,n_1} \delta_{k2,n_2+4}\right)  \label{VV}
\end{align}
which has 21 terms totally. Using this relation the perturbative   energy $\widetilde {E_n}$  and $\widetilde {E_{nm}}   $  become
\begin{align}
\widetilde {E_{n }}\equiv& \widetilde {E_{n_1,n_2}}=\left( n_1+{1\over2}\right) \omega _1+\left(n_2+{1\over2}\right) \omega _2+{3\over8} \ \(4 \left(n_1^2+7 n_1+9 n_2^2+3 \left(4 n_1+5\right) n_2+8\right) \cdot\bar V_4- \nn\\
& \frac{54 \left(n_1+n_2+1\right) \left(n_2+n_1 \left(2 n_2+1\right)+2\right) \cdot\bar V^2_4}{\omega _1+\omega _2}-\frac{27 \left(n_2^2+3 n_2+n_1 \left(4 n_2+2\right)+2\right)\cdot\bar V^2_3}{\omega _1+2 \omega _2}\)~~\label{En}
\end{align}
and $ \widetilde {E_{nm}}  = \widetilde {E_n}-\widetilde {E_m}$.
\subsubsection{Dominance of quartic interaction} \label{Dominance}
As shown by the matrix element $\<k_1,k_2|V|n_1, n_2\> $ in eq.(\ref{VV}),the cubic potential contribution scales as  $n^{3/2}$ in the large-$n$ limit, while the quartic potential contribution scales as  $n^{2}$.  Because the OTOC is obtained by summing over all energy states $n$, the quartic potential contribution dominates, while the cubic potential contribution is subleading and therefore suppressed.  The dominance property can also be read off from other analytic functions, including perturbative energy $\widetilde{E}$, perturbative  state $\widetilde{|{n_1,n_2}\>}$, perturbative matrix elements $\widetilde{x_{mn}}$,  $\widetilde{b_{nm}}$ and $c_n(t)$ in the following subsections.  This property is consistent with the Lyapunov exponent of helium being the same as that of pure  $\phi^4$ scalar field theory, i.e. $\lambda_L\sim T^{1/4}$.

\subsection{Perturbative  state $\widetilde{|{n_1,n_2}\>}$ }
To proceed we have to find the perturbative state $\widetilde {|{n_1,n_2}\>}$.   Its derivation is more involved, and the result is   expressed as 
\begin{align}
\widetilde {|{n_1,n_2}\>} =  |{n_1,n_2}\> +   |{n_1,n_2}\>_{f}+    |{n_1,n_2}\>_{ s}  ~~~\label{Nn}
\end{align}
where $ |{n_1,n_2}\>_{f}$ and $ |{n_1,n_2}\>_{ s}$ are the correction terms from first order and   second  order  perturbation respectively.  The results are
\begin{align}
&|n_1,n_2\>_{f}=  \nn\\
&\frac{9}{4} \left(\sqrt{n_1} \left(\sqrt{n_2-1} \sqrt{n_2} \left(\frac{\sqrt{n_1-1} \ | n_1-2,n_2-2\>}{\omega _1+\omega _2}\cdot \bar V_4+\frac{\sqrt{2} \    |n_1-1,n_2-2\>}{\omega _1+2 \omega _2}\cdot \bar V_3\right) +\right.\right.\nn\\
&\left.\sqrt{n_2+1} \sqrt{n_2+2}\ \left(\frac{\sqrt{n_1-1}\   |  n_1-2,n_2+2\>}{\omega _1-\omega _2}\cdot \bar V_4+\frac{\sqrt{2} \ |n_1-1,n_2+2\>}{\omega _1-2 \omega _2}\cdot \bar V_3\right)\right)+\nn\\
&\sqrt{n_1+1} \left(\sqrt{n_2-1} \sqrt{n_2}\ \left(-\frac{\sqrt{2}  \ |n_1+1,n_2-2\>}{\omega _1-2 \omega _2}\cdot \bar V_3-\frac{\sqrt{n_1+2}\  |n_1+2,n_2-2\>}{\omega _1-\omega _2}\cdot \bar V_4\right)+\right.  \nn\\
& \left.\left.\sqrt{n_2+1} \sqrt{n_2+2}\ \left(-\frac{\sqrt{2} \ |n_1+1,n_2+2\>}{\omega _1+2 \omega _2}\cdot \bar V_3-\frac{\sqrt{n_1+2} \  |n_1+2,n_2+2\>}{\omega _1+\omega _2}\cdot \bar V_4\right)\right)\right) 
\end{align}
\begin{align}
&|n_1,n_2\>_{s}=  \nn\\
&\frac{9}{32 \left(\omega _1+\omega _2\right){}^2}  \sqrt{n_1-3} \sqrt{n_1-2} \sqrt{n_1-1} \sqrt{n_1} \sqrt{n_2-1} \sqrt{n_2} \left(9 \sqrt{n_2-3} \sqrt{n_2-2}\cdot \bar V_4^2 \ |n_1-4,n_2-4\>+\right. \nn\\
&\left.\frac{2 \left(\omega _1+\omega _2\right)   \left(2 \left(n_1+9 n_2-16\right)  \left(\omega _1+2 \omega _2\right)\bar V_4^2+ \left(\omega _1+\omega _2\right)\bar V_3^2\right)}{\left(2 \omega _1+\omega _2\right) \left(\omega _1+2 \omega _2\right)} \ |n_1-4,n_2-2\>\right)+...
\end{align}
\subsection{Perturbative  matrix elements $\widetilde{x_{mn}}$,  $\widetilde{b_{nm}}$ and $c_n(t)$  }
Using the above relations, the matrix elements  $\widetilde  {x_{mn}} $ can be calculated as in the two-helium system. We then evaluate $\widetilde{b_{nm}}$ using  (\ref{bnm}).  Finally, we use the formula in (\ref{cn}),  i.e. ${ c_n(t)}  =    \sum_m(i\widetilde{b_{nm}})(i\widetilde{b_{nm}})^*$, to evaluate  the corresponding  microcanonical OTOC function $c_{n}(t)$.

\section{OTOC of  Three Helium Atoms: Numerical   Properties of $C_T(t)$}  \label{OTOC}
With the analytic form of $c_n(t)$ we then use the formula in (\ref{TC}), i.e. $C_T(t)={1\over Z}\sum_ne^{-\beta E_n}\,c_n(t)$,  to numerically evaluate the thermal  OTOC, $C_T(t)$. 

In this section, we analyze the properties of   $C_T(t)$ using the following parameters: $m= \hbar =1,~\omega_1=1, \omega_2=\sqrt 3$ by eq.(\ref{omega}),   and $ \bar V =0.01$. Note that the three-helium-atom system is related to interacting scalar field theory and to a system of coupled anharmonic oscillators.
\subsection{Mode summation and $C_T(t)$}
Using eq.(\ref{TC}) to evaluate  $C_T(t)$ we have to  sum over the mode index n,  where the summation ranges over $0\le n\le n_F$. We plot  figure 3  to show the   properties of $ C_T(t) $ at T=10 for various cutoff mode numbers, $n_F=30,40,50,$ and $60$. 
\\
\scalebox{0.4}{\hspace{6cm}\includegraphics{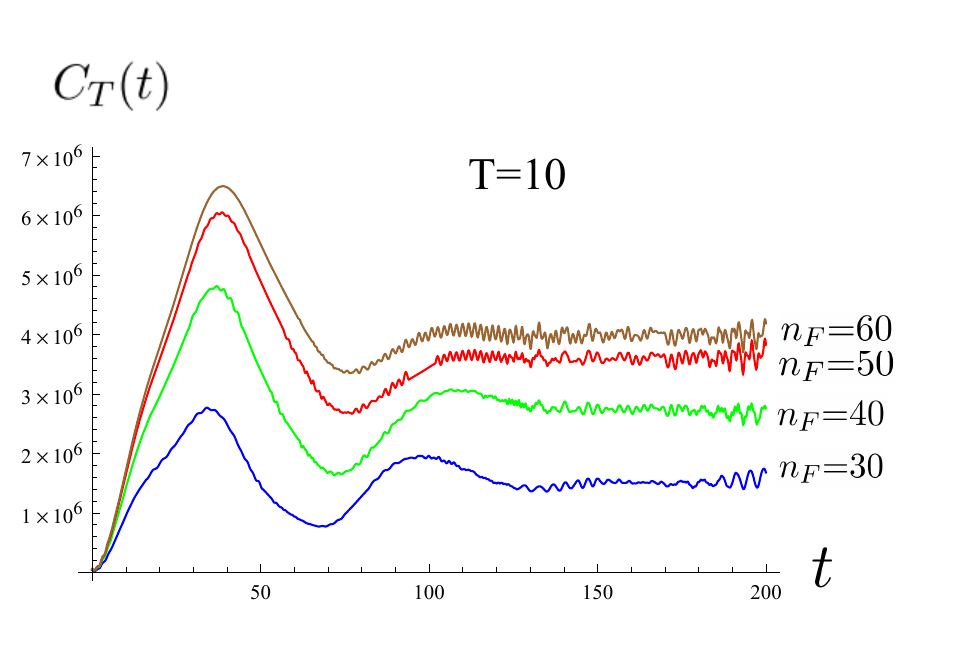}}
\\
{Figure 3 :     The OTOC  $C_T(t)$  as a function of time for various cutoff mode numbers  $n_F$. }
\\

We find that $C_T(t)$ for $n_F=50$ is closer to that for $n_F=60$.  Figure 4 in the following subsection is plotted using $n_F=60$.
\subsection{Exponential growth and Lyapunov exponent}
In Figure 4, we plot   $C_T(t)$,  for the system at temperature T=10  to clearly illustrate that the exponential growth occurs between the dissipation time $t_d\approx 1$ and  scrambling time $t_*\approx20$, at which $C_T(t)$ approaches half of its saturation value  \cite{Jahnke}. 
\\
\\
  \scalebox{0.6}{\hspace{8cm}\includegraphics{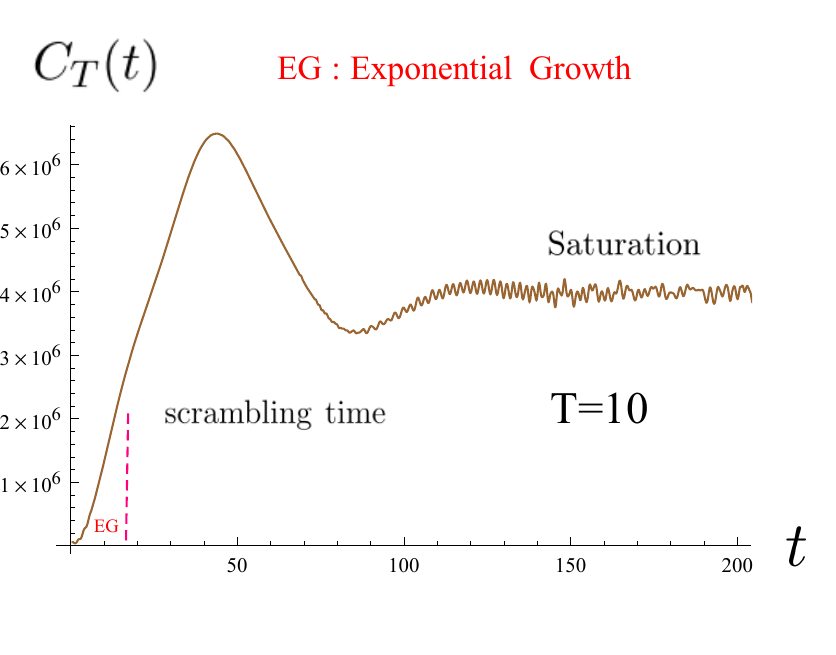}} 
\\
{Figure 4 : The exponential growth of $ C_T(t) $  within  the wide interval $1\le  t \lesssim 20$ for T=10. 
Note that $C_T(t)\sim e^{\lambda_L\cdot t}$ with $\lambda_L=0.18689  \pm 0.01327  \%$. See also Figure 5.
\\

After several numerical calculations we find that the  property of exponential growth  clearly shows in the systems  of $T>6$.
\subsection{Temperature dependence of Lyapunov exponent} \label{Temperature}
It is interesting to see that the temperature dependence of  Lyapunov in coupled anharmonic oscillator has a simple power law.  
\be
\lambda_L \sim \alpha\ T^{1/4},~~~~\alpha\sim0.10          \label{pl}
\ee
Note that the value and error of the Lyapunov exponent $\lambda_L$ in Eq.~(\ref{pl}) depend on the selected time interval.  The standard errors of the Lyapunov exponents obtained from fitting the data, shown in the table in Figure 5, are all less than 1\%.   
\\
\\
\scalebox{0.6}{\hspace{3cm}\includegraphics{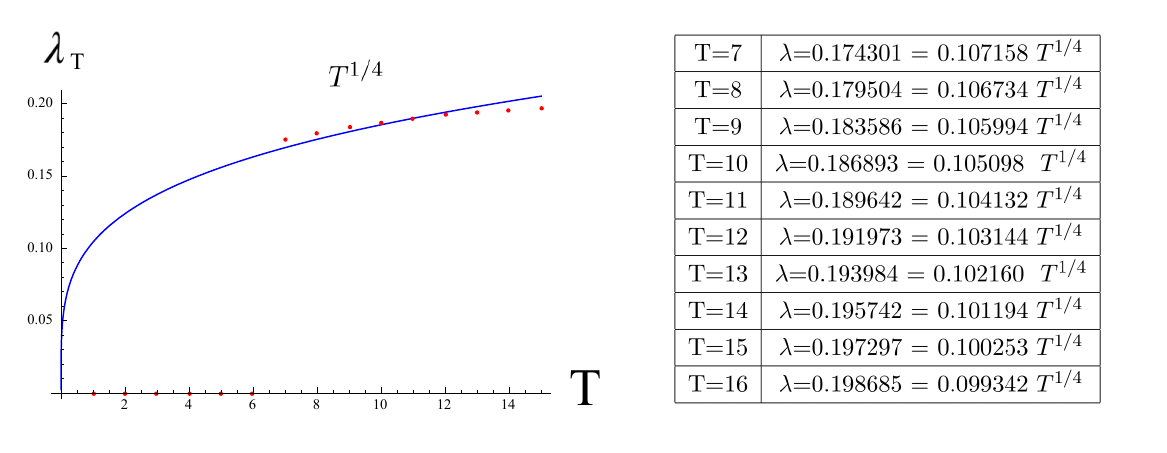}} 
 
\hspace{3cm}Figure 5 : Temperature dependence of  Lyapunov exponent  $\lambda_L$.
\\

 Note that the  $\lambda_L\sim T^{1/4}$ behavior in a quantum system was first identified in the coupled harmonic oscillators studied in \cite{Hashimoto20a}.  We follow their approach to present the proof in below.

 For the system of coupled anharmonic oscillators considered in eq.(\ref{VH3}) the  energy becomes 
\begin{align}
E=&{1\over 2m}( p^2_{x_1}+p^2_{x_2})  +{1\over2}V_2\cdot ( x_1^2+3\  x_2^2)+ V_3\cdot \left(  x_1^3+9 x_1  x_2^2\right)+ V_4\cdot\left( x_1^4+18  x_1^2 x_2^2+9  x_2^4 \right)\nn\\
\approx& {1\over 2m}( p^2_{x_1}+p^2_{x_2})  + V_4\cdot\left( x_1^4+18  x_1^2 x_2^2+9  x_2^4 \right) \label{red}
\end{align}
Since that in  the high energy limit the mass term and cubic interaction term  can be  ignored,  the energy of oscillators then reduces to  eq.(\ref{red}), which allows  a simple   scaling transformation 
\be
(x_1,x_2)\to (\lambda x_1,\lambda x_2),~E\to \lambda^4E,~t\to \lambda^{-1}t
\ee
where $\lambda$ is an arbitrary constant. Since the Lyapunov exponent has the dimension of inverse time, we obtain $\lambda_L\sim E^{1/4}$. Using the relation,  $E\sim T$, yields $\lambda_L\sim T^{1/4}$, as given in   eq.(\ref{Temperature}). Note that the property $\lambda_L\sim T^{1/4}$ satisfies the MSS bound condition  \cite{Maldacena15}.    
\\

In conclusion, the OTOC of three helium atoms exhibits exponential growth after the dissipation time, $t_d\approx1$ until the onset of the scrambling-time regime at $t_*\approx 20 $.  It then approaches a saturation value with slight oscillations after   $t\approx100$, as shown in Figures 3 and 4. In contrast, first-order perturbation theory predicts neither exponential growth nor saturation.
\section{Lattice Scalar Field and  Four-Helium-Atom System}
 \subsection{Four-helium-atom system}
We now extend the analysis of the three-helium-atom system presented in the  Section \ref {Three-helium} to a system of four helium atoms. The Hamiltonian for four helium atoms located at positions $X_1,X_2,X_3$, and $X_4$ along a one-dimensional line is
\begin{align}
H =& \({1\over 2m }\sum_{i=1}^4 P^2_{X_i}\)+   V(X_{12})+V(X_{23})+V(X_{34})+V(X_{41}),~~~X_{ij}= X_i-X_j   
\end{align}
where the last potential $V(X_{41})$, is added to model a closed-chain system. To simplify the Hamiltonian, as before, we introduce new normal coordinates $x_1, x_2, x_3$, and $x_4$, defined by
\begin{align}
X_1=&\frac{x_1}{2}-\frac{x_2}{\sqrt{2}}+\frac{x_4}{2},~~X_2= -\frac{x_1}{2}-\frac{x_3}{\sqrt{2}}+\frac{x_4}{2},\nn\\
X_3=& \frac{x_1}{2}+\frac{x_2}{\sqrt{2}}+\frac{x_4}{2},~~X_4= -\frac{x_1}{2}+\frac{x_3}{\sqrt{2}}+\frac{x_4}{2}
\end{align}
which leads to  the simple relations 
\begin{align} 
&   X_1^2+X_2^2+X_3^2 +X_4^2  =x_1^2+x_2^2+x_3^2+x_4^2  \\
&{1\over 2m }(P^2_{X_1}+P^2_{X_2}+P^2_{X_3}+P^2_{X_4})={1\over 2m }(P^2_{x_1}+P^2_{x_2}+P^2_{x_3}+P^2_{x_4})           
\end{align}
and
\begin{align}
   & X_{12}^2+X_{23}^2+X_{34}^2+X_{41}^2 = 2 \left(2 x_1^2+x_2^2+x_3^2\right)          \\
 & X_{12}^3+X_{23}^3+X_{34}^3+X_{41}^3 =   -12 x_1 x_2 x_3      \\
  &X_{12}^4+X_{23}^4+X_{34}^4+X_{41}^4 =4 x_1^4+x_2^4+x_3^4+12x_1^2 \left(x_2^2+x_3^2\right) +6 x_2^2 x_3^2
\end{align} 
To proceed, we expand  the potentials $V(X_{ij})$  about the stationary point $X_{s}$,  to fourth order,  as that in eq.(\ref{V}),   and  define $\bar x_i\equiv x_i-x_s$. This yields a simple Hamiltonian for studying the OTOC of the four helium atoms
{\color{blue}
\begin{align} 
H=&\( {P^2_{\bar x_4} \over 2m }+\bar V_0 \)+ { P^2_{\bar x_1}+P^2_{\bar x_2}+P^2_{\bar x_3}\over 2m }  +{1\over2}\bar V_2\cdot (2\bar x_1^2+ \bar x_2^2+ \bar x_3^2)+\nn\\
&\bar V_3\cdot \left( \bar x_1 \bar x_2 \bar x_3\right)+\bar V_4\cdot \left(4\bar x_1^4+\bar x_2^4+\bar x_3^4+6\left(2\bar x_1^2\bar x_2^2 +2\bar x_1^2\bar x_3^2 +\bar x_2^2\bar x_3^2 \right)   \right)   \label{4atom}
\end{align}
}
where we  redefine the constant parameters $\bar V_i$. 

The first part describes  a free   particle, which is trivial,  while the second part describes three  harmonic    oscillators   of frequency 
\be  
\tilde\omega_1=\sqrt{\bar2 V_2\over m},~~\tilde\omega_2=\tilde\omega_3=\sqrt{ \bar V_2\over m}  \label{omega4}
\ee 
respectively and are coupled to each other with cubic and  quartic  interactions.  
The Hamiltonian is separated into kinetic energy, quadratic and quartic potential terms, i.e.
 \begin{align}
    H&= H^{(0)}+  H_I   \\
 H^{(0)}&={1\over 2m} \( p_1^2+ p_2^2+p_3^2 \)+{1\over2}\( \tilde\omega_1^2x_1^2+  \tilde\omega_2 ^2 x_2^2+\tilde\omega_3 x_3^2  \)  \\
V  &= \bar V_3\cdot \left( \bar x_1 \bar x_2 \bar x_3\right)+\bar V_4\cdot \left(4\bar x_1^4+\bar x_2^4+\bar x_3^4+6\left(2\bar x_1^2\bar x_2^2 +2\bar x_1^2\bar x_3^2 +\bar x_2^2\bar x_3^2 \right)   \right)   \label{DV}
\end{align}
where the Hamiltonian $H^{(0)}$ describes the unperturbed harmonic energy and has a well known solution 
\be
&&H^{(0)} |n_1^{(0)},n_2^{(0)},n_3^{(0)} \>=E^{(0)}_n|n_1^{(0)},n_2^{(0)},n_3^{(0)} \>=\(   \tilde\omega_1 ^2+2 \omega_2 ^2 +{3\over2 }\) |n_1^{(0)},n_2^{(0)},n_3^{(0)}  \>    
\ee
Now, there are {\it three quantum numbers, $n_1^{(0)},n_2^{(0)}$ and $n_3^{(0)}$ in the unperturbed states} and, at first sight, by   the algorithms presented in the previous sections, we have to do  tedious calculations to find the OTOC property of the three coupled oscillators. 

In fact, according to the "dominance of quartic interaction" property established in Section \ref{Dominance}, only three terms of the interaction potential in Eq. \eqref{DV} need to be considered. That is in eq.(\ref{3}).
\subsubsection{Separation property}   \label{Separation}
To proceed, from the perturbation formulas, the central quantity to be evaluated explicitly is
\begin{align}
\<k^{(0)}_1, k^{(0)}_2,k^{(0)}_3 |12\bar V_4\cdot \bar x_1^2\bar x_2^2 +12\bar V_4\cdot \bar x_1^2\bar x_3^2 +6\bar V_4\cdot \bar x_2^2\bar x_3^2 |n^{(0)}_1, n^{(0)}_2,n^{(0)}_3\>   \label{3}
\end{align}
Then,  for example,   the first term in above equation  can be reduced to a simple result
\begin{align}
12V_4\cdot \<k^{(0)}_1, k^{(0)}_2,k^{(0)}_3 | \bar x_1^2\bar x_2^2|n^{(0)}_1, n^{(0)}_2,n^{(0)}_3\>=12V_4\cdot\<k^{(0)}_1, k^{(0)}_2 |\bar x_1^2\bar x_2^2|n^{(0)}_1, n^{(0)}_2 \>\cdot \delta_{k^{(0)}_3, n^{(0)}_3}
\end{align}
In this way, the central quantity to be evaluated, which involves three quantum numbers in the four-helium-atom system, {\it separates} into one involving two quantum numbers in the three-helium-atom system and  a simple delta function. As a result of the {\it"separation property"}, the quantum-chaos behavior of the four-helium-atom system, such as  $\lambda_L\sim T^{1/4}$, is the same as that of the three-helium-atom system.
\subsection{Lattice scalar field theory: a four-site linear chain}
The lattice Hamiltonian of  scalar field theory derived in eq.(\ref{HH}) is 
\be
 H_{\vec n}= \frac{P(\vec n)^2}{2M}+\frac12 M \[\tilde\omega^2 X(\vec n)^2+\Omega^2\sum_i\left( X(\vec n)-X(\vec n-\hat{a}_i)\right)^2+2\lambda_3\,X(\vec n)^3+2\lambda_4\,X(\vec n)^4\]  
\ee 
where $\vec n$ is an unit vector.    We consider the four-site linear closed chain, $\vec n=\{1,2,3,4\}$, and use a new normal coordinate\footnote{Unlike the normal coordinates in our previous paper \cite{Huang25}, the new ones satisfy the "separation property" of Subsection \ref{Separation}. This property is key to the similar quantum chaotic behavior of the three-site and four-site lattice systems and of the lattice scalar field theory at four sites.}

\begin{align}
&X_1=\frac{x_1}{2}-\frac{x_2}{2}+\frac{x_3}{2},~~X_2=-\frac{x_1}{2}-\frac{x_2}{2}-\frac{x_3}{2},  \\
&X_3=\frac{x_1}{2}+\frac{x_2}{2}-\frac{x_3}{2},~~X_4= -\frac{x_1}{2}+\frac{x_2}{2}+\frac{x_3}{2}
\end{align}
which does not depend on the coordinate $x_4$ and corresponds to a free field localized at $x_4=0$.  The new normal coordinates lead to the following simple relations:
\begin{align}
&  X_1^2+X_2^2+X_3^2+X_4^2=      x_1^2+x_2^2+x_3^2      \\
&{1\over 2M }(P^2_{X_1}+P^2_{X_2}+P^2_{X_3}+P^2_{X_4})={1\over 2M}(P^2_{x_1}+P^2_{x_2}+P^2_{x_3}+P^2_{x_4}) 
\end{align}
and
\begin{align}
&\left(X_1-X_2\right){}^2+\left(X_2-X_3\right){}^2+\left(X_3-X_4\right){}^2+\left(X_4-X_1\right){}^2=2 \left(2 x_1^2+x_2^2+x_3^2\right)                   \\
&X_1^3+X_2^3+X_3^3+X_4^3= -3 x_1 x_2 x_3                  \\
&    X_1^4+X_2^4+X_3^4+X_4^4=  \frac{1}{4} \left(x_1^4+x_2^4+x_3^4+6 \left(x_1^2 x_2^2+x_2^2x_3^2+x_1^2x_3^2\right)  \right)
\end{align}
The Hamiltonian, besides the decoupled free mode of momentum $P^2_{  x_4}$,  becomes
{\color{blue}\begin{align} 
H=& { P^2_{  x_1}+P^2_{  x_2}+P^2_{  x_3}\over 2M }  + \tilde\omega^2\cdot (   x_1^2+  x_2^2+   x_3^2)+\tilde \Omega^2\cdot (2  x_1^2+  x_2^2+   x_3^2)+\nn\\
&\tilde \lambda_3\cdot \left( \bar x_1 \bar x_2 \bar x_3\right)+{\tilde\lambda_4 }\cdot   \left(x_1^4+x_2^4+x_3^4+6 \left(x_1^2 x_2^2+x_2^2x_3^2+x_1^2x_3^2\right)  \right)  \label{4phi}
\end{align}}
where we  redefine the  parameters $\tilde \omega_3,\tilde \Omega_3,\tilde \lambda_3$ and $\tilde\lambda_4$ up to  simple constants. 

Now, we see that   eq.(\ref{4atom}), the Hamiltonian of the four-helium-atom system, and eq.(\ref{4phi}),  the lattice Hamiltonian of $\phi_3+\phi_4$ theory  on four lattice points, have the same dependence on the coordinates $x_i$,	while their  coefficients are different, as stated in the abstract.   The same argument also leads to  that  the quantum-chaos behavior of the  lattice Hamiltonian of $\phi_3+\phi_4$ theory is characterized by $\lambda_L\sim T^{1/4}$ too.  It is expected that the property also shown in large N helium-atom system.
\section{Duality and  coordinate transformation}
The OTOC is calculated in the normal coordinates $x_i$,  which are constructed from the field coordinates   $X_i$, and are not unique. The examples in this paper use a special set of normal coordinates that gives the OTOC a simple functional form and useful properties, such as separability, which make its behavior easy to see.  We will see in this section that there are  an interesting duality properties  between systems of lattice scalar field and helium atoms.
\subsection{Duality of three lattice points}
Consider first the case of scalar field theory on three lattice point and three-helium-atom system.  The potentials of  lattice scalar field, in Sec.{\ref{Scalar} and helium atoms  in Sec.{\ref{Helium}} are  
\begin{align}
 V_{\Phi} = & \omega^2(X_1^2+X_2^2+X_3^2) +\Omega^2\( (X_1-X_2)^2+(X_2-X_3)^2+(X_3-X_1)^2 \)\nn\\
&+\lambda_3(X_1^3+X_2^3+X_3^3)+ \lambda_4(X_1^4+X_2^4+X_3^4)  \label{VPhi}\\
V_{\text{helium}}(\tilde V_i)=&\tilde V_2\( (X_1-X_2)^2+(X_2-X_3)^2+(X_3-X_1)^2 \)\nn\\
&+ \sum_{n=3}^4 \tilde V_n\( (X_1-X_2)^n+(X_2-X_3)^n+(X_3-X_1)^n \)    \label{VH}
\end{align}
respectively.  The dual transformation we will consider is 
\begin{align}
&\boxed{X_1\Rightarrow X_1-X_2,~~X_2\Rightarrow X_2-X_3,~~X_3\Rightarrow X_3-X_1}  \label{dual}
\end{align}
The transformation automatically maps the functional forms of cubic and quartic potentials in scalar field theory to those of helium systems and we investigate only the transformation of the quadratic potential in below.

The dual transformation  leads to 
\begin{align}
&\left(X_1-X_2\right){}^2+\left(X_2-X_3\right){}^2+\left(X_3-X_1\right){}^2  \Rightarrow 6 \left(X_1^2-\left(X_2+X_3\right) X_1+X_2^2+X_3^2-X_2 X_3\right)\\      
&
X_1^2+X_2^2+X_3^2\Rightarrow \left(X_1-X_2\right){}^2+\left(X_2-X_3\right){}^2+ \left(X_3-X_1\right){}^2\nn\\
&~~~~~~~~~~~~~~~~~~~= 2   \left(X_1^2-\left(X_2+X_3\right) X_1+X_2^2+X_3^2-X_2 X_3\right)
\end{align}
which implies
\begin{align}
V_\Phi\Rightarrow &( \omega^2+3\Omega^2)\( (X_1-X_2)^2+(X_2-X_3)^2+(X_3-X_1)^2 \)\nn\\
&+\sum_{n=3}^4 \lambda_n\( (X_1-X_2)^n+(X_2-X_3)^n+(X_3-X_1)^n \)
\end{align}
Comparing above relation to $V_{\text{helium}}$  in eq.(\ref{VH}) we conclude that the potential of scalar field theory, $V_\Phi(\omega , \Omega ,\lambda_3,\lambda_4)$,  dual to the potential of helium system,  $ V_{\text{helium}}(\tilde V_2,\tilde V_3,\tilde V_4)$, with parameter $\{\tilde V_2=\omega^2+ 3\Omega^2,\tilde V_3=\lambda_3,\tilde V_4= \lambda_4\}$. That is
\be
\boxed{  V_\Phi(\omega, \Omega,\lambda_2,\lambda_3,\lambda_4)\Rightarrow    V_{\text{helium}}(\tilde V_2=\omega^2+ 3\Omega^2,\tilde V_3=\lambda_3,\tilde V_4= \lambda_4)      }  \label{dual2}
\ee
The duality Eq.(\ref{dual2}) from Eq.(\ref{dual}) are found only in the closed chain of three linear lattice points. 

We present the following two subsections to explicitly see how the duality transformation changes the potential and how the closed chain plays a crucial role.
\subsubsection{Example A}  \label{An}
Consider an example with the   coordinate transformation  in eq.(\ref{x3})  
\be
X_1\to x_1+\sqrt{3\over 2}x_2,~X_2\to - x_1,~X_3\to  x_1-\sqrt{3\over 2}x_2        
\ee
The potential $V_{\Phi} $ defines in eq.(\ref{VPhi}) becomes
\begin{align}
V_{\Phi} = &3 \left(x_1^2+x_2^2\right) \omega ^2+\left(8 x_1^2+3 x_2^2\right) \Omega ^2+\lambda _3 \left(x_1^3+9 x_2^2 x_1\right)+\frac{3}{2} \lambda _4 \left(2 x_1^4+12 x_2^2 x_1^2+3 x_2^4\right)  \\
V_{\Phi} =& 3 \left(x_1^2+x_2^2\right) \omega ^2+\left(8 x_1^2+9 x_2^2\right) \Omega ^2+\lambda _3 \left(x_1^3+9 x_2^2 x_1\right)+\frac{3}{2} \lambda _4 \left(2 x_1^4+12 x_2^2 x_1^2+3 x_2^4\right)  
\end{align}
for the open chain and the closed chain, respectively. {\it Both cases lead to the same Hamiltonian in Eq.(\ref{V1}), albeit with a slightly different parameter.}

On the other hand, The potential $V_{\text{helium}}(\tilde V_i)$ defines in eq.(\ref{VH}) becomes
\begin{align}
V_{\text{helium}}(\tilde V_i)= & V_2 \left(8 x_1^2+3 x_2^2\right)+3 \sqrt{\frac{3}{2}} V_3 x_2 \left(8 x_1^2+x_2^2\right)+\frac{1}{2} V_4 \left(64 x_1^4+144 x_2^2 x_1^2+9 x_2^4\right)   \\
V_{\text{helium}}(\tilde V_i)=& V_2 \left(8 x_1^2+9 x_2^2\right)+3 \sqrt{\frac{3}{2}} V_3 x_2 \left(8 x_1^2-3 x_2^2\right)+\frac{1}{2} V_4 \left(8 x_1^2+9 x_2^2\right){}^2    \label{D1}
\end{align}
for the open chain and the closed chain, respectively.

To proceed,  using the  dual transformation eq.(\ref{dual}) the coordinate transformation becomes 
\be
X_1\to \ 2x_1+ \sqrt{3\over 2}x_2, X_2\to -2x_1+\sqrt{3\over 2}x_2,\ X_3\to -2 \sqrt{3\over 2}x_2
\ee
and the potential $V_{\Phi} $  for the closes chain  becomes
\begin{align}
V^{\text{dual}}_{\Phi} =& ( \omega ^2+3 \Omega ^2)\left(8 x_1^2+9 x_2^2\right)+  3 \sqrt{\frac{3}{2}} \lambda _3 x_2 \left(8 x_1^2-3 x_2^2\right)+\frac{1}{2} \lambda _4 \left(8 x_1^2+9 x_2^2\right){}^2 \label{D2}
\end{align} 
Therefore, we see that eq.(\ref{D1}) and eq.(\ref{D2}) are consistent with the duality relation eq. (\ref{dual2}).

Note that {the quadratic potential from the open chain  is $ \omega ^2\left(8 x_1^2+9 x_2^2\right)+\frac{\Omega ^2}{2} \left(40 x_1^2-12 \sqrt{6} x_1 x_2+27 x_2^2\right) $     which contains cross term $\sim  x_1 x_2$ and is not what we want.}

\subsubsection{Example B}  \label{Bn}
Consider another  example with the   coordinate transformation  in eq.(\ref{x33})  
\be
X_1\to \frac{x_1}{\sqrt{2}}+\frac{x_2}{\sqrt{6}}+\frac{x_3}{\sqrt{3}},\ X_2\to -\frac{2 x_2}{\sqrt{6}}+\frac{x_3}{\sqrt{3}},\ X_3\to -\frac{x_1}{\sqrt{2}}+\frac{x_2}{\sqrt{6}}+\frac{x_3}{\sqrt{3}}       
\ee
The potential $V_{\text{helium}} $ defines in eq.(\ref{VPhi}) becomes
\begin{align}
V_{\text{helium}} = &V_2 \left(x_1^2+3 x_2^2\right)+\frac{V_3 x_1 \left(x_1^2+9 x_2^2\right)}{\sqrt{2}}+\frac{1}{2} V_4 \left(x_1^4+18 x_2^2 x_1^2+9 x_2^4\right) \\
V_{\text{helium}} =&3 V_2 \left(x_1^2+x_2^2\right)-\frac{3 V_3 x_1 \left(x_1^2-3 x_2^2\right)}{\sqrt{2}}+\frac{9}{2} V_4 \left(x_1^2+x_2^2\right){}^2   \label{D1c}
\end{align}
for the open chain and the closed chain, respectively. {\it Both cases lead to the Hamiltonians in Eq.(\ref{VH3}) and Eq.(\ref{VH3c}) respectively, albeit with a  different parameter notation.}

To proceed,  using the  dual transformation eq.(\ref{dual}) the coordinate transformation now becomes
\be
X_1\to \frac{x_1}{\sqrt{2}}+\frac{3 x_2}{\sqrt{6}},~X_2\to \frac{x_1}{\sqrt{2}}-\frac{3 x_2}{\sqrt{6}},~X_3\to -\frac{2 x_1}{\sqrt{2}}
\ee
and the potential $V_{\Phi} $  for the closed chain  becomes
\begin{align}
V^{\text{dual}}_{\Phi} =&3(\omega ^2+3 \Omega ^2) -\frac{3 \lambda _3 x_1 \left(x_1^2-3 x_2^2\right)}{\sqrt{2}}+\frac{9}{2} \lambda _2 \left(x_1^2+x_2^2\right){}^2  \label{D2c}
\end{align} 
Therefore, we see that eq.(\ref{D1c}) and eq.(\ref{D2c}) are consistent with the duality relation eq.(\ref{dual2}).

Note that {the quadratic potential from the open chain  is $3 \omega ^2 \left(x_1^2+x_2^2\right)+\frac{3}{2}  \Omega ^2\left(3 x_1^2-2 \sqrt{3} x_2 x_1+5 x_2^2\right)$     which contains cross term $\sim  x_1 x_2$ and is not what we want.}
\subsection{Duality of four lattice points and five lattice points}
Consider next the case of scalar field theory on four lattice point and four-helium-atom system.  To proceed we define $X_{i,j}\equiv X_{i}-X_{j}$. The potentials of  lattice scalar field, in   Sec.{\ref{Scalar}} and of helium atoms in  Sec.{\ref{Helium}}   are  expressed as 
\begin{align}
 V_{\Phi} = & \omega^2(X_1^2+X_2^2+X_3^2+X_4^2) +\Omega^2\( X_{1,2}^2 +X_{2,3}^2+ X_{3,4}^2+ X_{4,1}^2 \),~~   \nn\\
&+\lambda_3(X_1^3+X_2^3+X_3^3+X_4^3)+ \lambda_4(X_1^4+X_2^4+X_3^4+X_4^4)  \label{VPhi22}\\
V_{\text{helium}}(\tilde V_i)=&\tilde V_2\( X_{1,2}^2 +X_{2,3}^2+ X_{3,4}^2+ X_{4,1}^2 \) + \sum_{n=3}^4 \tilde V_n\( X_{1,2}^n +X_{2,3}^n+ X_{3,4}^n+ X_{4,1}^n \)     \label{VH2}
\end{align}
respectively.  The dual transformation we will consider is 
\begin{align}
&\boxed{X_1\Rightarrow  X_{1,2},~~X_2\Rightarrow  X_{2,3},~~X_3\Rightarrow  X_{3,4}, ~~X_4\Rightarrow  X_{4,1}}   \label{dual4a}
\end{align}
The transformation automatically maps the functional forms of cubic and quartic potentials in scalar field theory to those of helium systems and we investigate only the transformation of the quadratic potential,$V_{\Phi}^{(2)}$, in below.

After applying dual transformations, the calculations yield 
\begin{align}
V_{\Phi}^{(2)} \Rightarrow &\ (\omega^2+4 \Omega ^2) \( X_{1,2}^2 +X_{2,3}^2+ X_{3,4}^2+ X_{4,1}^2 \)  -2\Omega ^2 \left(X_{1,3}^2+ X_{2,4}^2\right)
\end{align}
in which the first part, the terms $\sim (\omega^2+4 \Omega ^2)$, is just the  $V^{2}_{\text{helium}}(\tilde V_i)$  while with
\begin{align}
\tilde V_2 \Rightarrow \omega ^2+4 \Omega ^2 
\end{align}

Comparing above relation to $V_{\text{helium}}$  in eq.(\ref{VH2}) we conclude that the potential of scalar field theory, $V_\Phi(\omega , \Omega ,\lambda_3,\lambda_4)$,  dual to the potential of helium system,  $ V_{\text{helium}}(\tilde V_2,\tilde V_3,\tilde V_4)$, with parameter : $ \tilde V_2=\omega^2+ 4\Omega^2,\tilde V_3=\lambda_3,\tilde V_4= \lambda_4 $, and  with two additional terms. That is
{\color{blue}
\begin{align}
   V_\Phi(\omega, \Omega,\lambda_2,\lambda_3,\lambda_4)\Rightarrow&    V_{\text{helium}}(\tilde V_2=\omega^2+ 4\Omega^2,\tilde V_3=\lambda_3,\tilde V_4= \lambda_4) -\text{extra[4]}\nn\\
&\text{extra[4]}= 2\Omega ^2 \left(X_{1,3}^2+ X_{2,4}^2\right)         \label{dual4b}
\end{align}
}
 The duality Eq.(\ref{dual4b}) from Eq.(\ref{dual4a}) are found only in the closed chain systems. 

The same method can be applied to  find the duality between scalar field theory at more lattice point  and  more helium atom system.  For the five lattice points we find that  under dual transformation
\begin{align}
&\boxed{X_1\Rightarrow X_{1,2},~~X_2\Rightarrow X_{2,3},~~X_3\Rightarrow X_{3,4},~~X_4\Rightarrow X_{4,5},~~X_5\Rightarrow X_{5,1}}   \label{dual5a}
\end{align}
the dual relation between  five lattice sites and five-helium-atom system  is 
{\color{blue}
\begin{align}
   V_\Phi(\omega, \Omega,\lambda_2,\lambda_3,\lambda_4)\Rightarrow&    V_{\text{helium}}(\tilde V_2=\omega^2+ 4\Omega^2,\tilde V_3=\lambda_3,\tilde V_4= \lambda_4) -\text{extra[5]}\nn\\
&\text{extra[5]}= \Omega ^2 \left(X_{1,3}^2+ X_{1,4}^2+ X_{2,4}^2+ X_{2,5}^2+ X_{3,5}^2\right)         \label{dual5b}
\end{align}
}
The duality Eq.(\ref{dual5b}) from Eq.(\ref{dual5a}) is found only in the closed chain systems. 
\subsection{Duality of N lattice points}
The  same method can be applied to find the duality between scalar field theory at "N" lattice points  and  "N"- helium-atom system.  The results are
{\color{blue}
\begin{align}
  \boxed{ H_\Phi(\omega, \Omega,\lambda_2,\lambda_3,\lambda_4)\Rightarrow     H_{\text{helium}}(\tilde V_2=\omega^2+ 4\Omega^2,\tilde V_3=\lambda_3,\tilde V_4= \lambda_4) -\text{extra[N]}   }  \label{dualN}
\end{align}
}
where
\begin{align}
&\text{extra[5]}=     \Omega ^2 \left(X_{1,3}^2+ {\color{red}X_{1,4}^2}+ X_{2,4}^2+{\color{red} X_{2,5}^2}+ X_{3,5}^2\right)                       \\
&\text{extra[6]}=  \Omega ^2 \left(X_{1,3}^2+{\color{red}X_{1,5}^2}+X_{2,4}^2+{\color{red}X_{2,6}^2}+X_{3,5}^2+X_{4,6}^2\right)                    \\
&\text{extra[7]}=   \Omega ^2 \left(X_{1,3}^2+{\color{red}X_{1,6}^2}+X_{2,4}^2+{\color{red}X_{2,7}^2}+X_{3,5}^2+X_{4,6}^2+X_{5,7}^2\right)                   \\
&\text{extra[8]}=  \Omega ^2 \left(X_{1,3}^2+{\color{red}X_{1,7}^2}+X_{2,4}^2+{\color{red}X_{2,8}^2}+X_{3,5}^2+ X_{4,6}^2+X_{5,7}^2+X_{6,8}^2\right) 
\end{align}
Then,   the sequence function of extra terms for $N\ge 5$ is
{\color{blue}
\begin{align}
 \text{extra[N]}=
 \Omega^2 \left({\color{red}X_{1,N-1}^2 +X_{2,N}^2}+ \sum_{k=3}^N X_{k-2,k}^2 \right) 
\label{dualNb}
\end{align}   }
 It has been verified that the sequence function agrees with the explicit terms for extra[9], extra[10] and extra[11].
\subsection{Comments on the extra terms in duality}
We comment on the extra terms in the duality relations, Eq.(\ref{dual4b}), Eq.(\ref{dual5b})  and Eq.(\ref{dualNb}).

1. The dual transformations of coordinate  in eq.(\ref{dual}),  eq.(\ref{dual4a}), and eq.(\ref{dual5a}), are like that in the Ising model, in which the site variable, $X_i$,   is dual to the link variable, $X_{ij}$. 

2. In  lattice scalar field theory and the helium-atom system, the potential involves only nearest-neighbor field interactions. However, the {\it dual transformation of  scalar field theory will produce additional interactions, i.e. the extra terms}.  In the simplest system with three lattice sites, there are only three nearest-neighbor field interactions,  $X_{12}$, $X_{23}$,  and $X_{31}$,  which are just the all-pair site interactions. Thus, there are no extra terms in eq.(\ref{dual2}).

3. We are considering the one dimensional  linear chain mode. The nearest-neighbor field interactions depend on, for example $X_{12}^2 =(X_1-X_2)^2$ while the next-nearest-neighbor field interactions depend on, for example $X_{13}^2 =(X_1-X3)^2$. When we investigate the low energy property, such as the superfluid chaos,  the quantum fluctuation is small and, because that $X_{13}^2>X_{12}^2$,  the nearest-neighbor field interactions dominate and the extra terms could be neglected.  In this way, $ H_\Phi(\omega, \Omega,\lambda_2,\lambda_3,\lambda_4)\Rightarrow     H_{\text{helium}}(\tilde V_2=\omega^2+ 4\Omega^2,\tilde V_3=\lambda_3,\tilde V_4= \lambda_4)$,  and both systems have the same Hamiltonian and thus the same OTOC, while the normal coordinates of helium are obtained from those in scalar field theory after the dual transformation.

4.  Note that the potential in helium system used eq.(\ref{V}) is $V(r)=  \bar V_0+\bar V_2\cdot \bar r^2+\bar V_3\cdot \bar r^3+\bar V_4\cdot \bar r^4$.  This kind of potential could also appear in other systems beyond the Lennard-Jones potential. We use this potential to describe the superfluid because quantum chaos in the helium system occurs at low temperatures, and the higher-order terms in the potential $V(r)$
 are negligible.
 \section{Conclusion}
In this paper we establish the relationship between massive scalar field theory on a lattice with $\Phi^3$ and $\Phi^4$  potentials and a superfluid in which helium atoms are linked by van der Waals forces and vibrate about their equilibrium positions.  We find that both systems are described by the same Hamiltonian, that of the coupled anharmonic oscillator, but with different potential coefficients.

We first investigate  the three-helium-atom system and use  Hashimoto’s approach to  evaluate the OTOC therein. In contrast to the previous studies we  calculate  the OTOC  by second quantization method in  perturbative approximation, which could give a few  useful analytical relations.
The relation leads to a "dominance of the quartic interaction", i.e., the temperature dependence of the Lyapunov exponent, $\lambda_L\sim T^{1/4}$, comes from the $\Phi^4$, while the $\Phi^3$  part is suppressed.  After a series of calculations  we identify the potential coefficients and temperature at which quantum chaos emerges.  Some figures are presented to illustrate the property clearly.

We further analyze the four-helium-atom system and a four-site lattice scalar field theory with  $\Phi^3$ and $\Phi^4$  interactions on four lattice points. We success in finding the proper normal coordinates in both systems which satisfy the "separation property".  As a result,  they show quantum chaotic behavior similar to that of the three-helium-atom system and three-site lattice systems.  We extend our investigation to N-site systems. We derive the duality between the scalar field theory on N lattice sites and the N-helium-atom system, and offer several comments on their properties.

Finally, our study is limited to the one-dimensional system. The OTOC behavior we observe may also appear in higher-dimensional systems, but this requires further investigation. An interesting question is whether experiments can show that the Lyapunov exponent of a superfluid scales as $\lambda_L\sim T^{1/4}$.
\\


\begin{center} 
{\bf  \large References}
\end{center}
 

\begin{enumerate}
 \bibitem{Larkin} A. I. Larkin and Y. N. Ovchinnikov,  “Quasiclassical method in the theory of
superconductivity,” JETP 28, 6 (1969) 1200.
 \bibitem{Kitaev15} A. Kitaev, “A simple model of quantum holography,”  in KITP
Strings Seminar and Entanglement 2015 Program (2015).
 \bibitem{Sachdev}  S. Sachdev and J. Ye, “Gapless spin fluid ground state in a random, quantum Heisenberg
magnet,” Phys. Rev. Lett. 70, 3339 (1993) [cond-mat/9212030].
 \bibitem{Maldacena15} J. Maldacena, S. H. Shenker, and D. Stanford, “A bound on chaos,” JHEP 08 (2016) 106 [arXiv:1503.01409 [hep-th]]
\bibitem{Maldacena16}J. Maldacena and D. Stanford, “Remarks on the Sachdev-Ye-Kitaev model,” Phys. Rev. D 94, no. 10, 106002 (2016) [arXiv:1604.07818 [hep-th]].
 \bibitem{Kitaev15c} A. Kitaev and  S. J.  Suh, “The soft mode in the Sachdev-Ye-Kitaev model and its gravity dual,”  JHEP 05 (2018)183 [	arXiv:1711.08467 [hep-th]]


\bibitem{Shenker13a} S. H. Shenker and D. Stanford, “Black holes and the butterfly effect,” JHEP 03 (2014) 067 [arXiv:1306.0622] 
 \bibitem{Shenker14} S. H. Shenker and D. Stanford, “Stringy effects in scrambling,”  JHEP. 05 (2015) 132  [arXiv:1412.6087 [hep-th]] 
 \bibitem{Roberts14} D. A. Roberts and D. Stanford, “Two-dimensional conformal field theory and the butterfly effect,”  PRL. 115 (2015) 131603  [arXiv:1412.5123 [hep-th]] 
\bibitem{Shenker13b} S.H. Shenker and D. Stanford, “Multiple Shocks,” JHEP 12 (2014) 046 [arXiv:1312.3296 [hep-th]]
\bibitem{Susskind} D. A. Roberts, D. Stanford and L. Susskind, ``Localized shocks,'' JHEP 1503 (2015)
051 [arXiv:1409.8180 [hep-th]] 

 \bibitem{Verlinde} G. J. Turiaci and H. L. Verlinde, ``On CFT and Quantum Chaos,''  JHEP 1612 (2016) 110 [arXiv:1603.03020 [hep-th]]

\bibitem{Andrade} T. Andrade, S. Fischetti, D, Marolf, S. F. Ross and M. Rozali, ``Entanglement and Correlations near Extremality CFTs dual to Reissner-Nordstrom $AdS_5$,'' JHEP 4 (2014) 23 [arXiv:1312.2839 [hep-th]].
\bibitem{Ross} A.P. Reynolds and S.F. Ross, “Butterflies with rotation and charge,” Class. Quant. Grav. 33
(2016) 215008 [arXiv:1604.04099 [hep-th]]
\bibitem{Huang16}  Wung-Hong Huang  and  Yi-Hsien Du, “Butterfly Effect and Holographic Mutual Information under External Field and Spatial Noncommutativity,”  JHEP 02(2017)032   [arXiv: 1609.08841 [hep-th]] 
\bibitem{Huang17}  Wung-Hong Huang, “Holographic Butterfly Velocities in Brane Geometry and Einstein-Gauss-Bonnet Gravity with Matters,” Phys. Rev. D 97 (2018) 066020  [arXiv:1710.05765 [hep-th]] 
\bibitem{Huang18}  Wung-Hong Huang, “Butterfly Velocity in Quadratic Gravity,” Class. Quantum Grav. 35 (2018)195004  [arXiv:arXiv:1804.05527 [hep-th]] 
\bibitem{Hashimoto17}  K. Hashimoto, K. Murata and R. Yoshii, “Out-of-time-order correlators in quantum
mechanics,” JHEP 1710, 138 (2017) [arXiv:1703.09435 [hep-th]]  
 \bibitem{Hashimoto20a} T. Akutagawa, K. Hashimoto, T. Sasaki, and R. Watanabe, “Out-of-time-
order correlator in coupled harmonic oscillators,” JHEP 08 (2020) 013 [arXiv:2004.04381 [hep-th]]
 \bibitem{Hashimoto20b} K. Hashimoto, K-B Huh, K-Y Kim, and R. Watanabe, “Exponential growth of out-of-time-order correlator without chaos: inverted harmonic oscillator,” JHEP 11 (2020) 068 [arXiv: 2007.04746 [hep-th]]


\bibitem{Savvidy} G. Savvidy, “Classical and Quantum Mechanics of Nonabelian Gauge Fields,” Nucl. Phys. B 246 (1984) 302


\bibitem{Swingle-a} D. Chowdhury and B. Swingle, “Onset of many-body chaos in the O(N) model,” Phys. Rev D 96 (2017)  065005 [arXiv:1703.02545 [cond-mat.str-el]]
\bibitem{Romatschke} P.  Romatschke, “Quantum mechanical out-of-time-ordered-correlators for the anharmonic (quartic) oscillator,” JHEP, 2101 (2021) 030  [arXiv:2008.06056 [hep-th]] 

 \bibitem{Huang2013} Wung-Hong Huang, “Perturbative OTOC and Quantum Chaos in Harmonic Oscillators : Second Quantization Method,” [arXiv : 2306.03644 [hep-th]].

\bibitem{Huang2311}Wung-Hong Huang, “Second-order Perturbative OTOC of Anharmonic Oscillators,” [arXiv: 2311.04541].
\bibitem{Huang2407}Wung-Hong Huang, “Third-order Perturbative OTOC of Anharmonic Oscillators,” [arXiv: 2407.17500].
 \bibitem{Huang25} Wung-Hong Huang, “OTOC and Quamtum Chaos of Interacting Scalar Fields,”  JHEP 05 (2026) 072[arXiv : 2512.21023 [hep-th]].


\bibitem{Jahnke} V. Jahnke, “Recent developments in the holographic description of quantum chaos,” Adv. High Energy Phys. 2019, 9632708 (2019) [arXiv:1811.06949[[hep-th]]]
\end{enumerate}
\end{document}